\documentclass[aps,prl,twocolumn,superscriptaddress,nofootinbib,showkeys=false,longbibliography]{revtex4-2}

\usepackage{graphicx}
\usepackage{amsmath,amssymb}
\usepackage{bm}
\usepackage[range-phrase=--,range-units=single]{siunitx}
\DeclareSIUnit\sccm{sccm}
\DeclareSIUnit[quantity-product = {}]{\percent}{\%}
\usepackage{xcolor}
\usepackage[colorlinks=true,linkcolor=blue!60!black,citecolor=blue!60!black,urlcolor=blue!60!black]{hyperref}
\usepackage{booktabs}

\newcommand{\THF}[1]{\ensuremath{{}^{229}\mathrm{ThF}\if\relax\detokenize{#1}\relax^{+}\else_{#1}^{+}\fi}}
\newcommand{\THION}[1]{\ensuremath{{}^{229}\mathrm{Th}^{#1+}}}
\newcommand{\THNEU}{\ensuremath{^{229}\mathrm{Th}}}
\newcommand{\U}{\ensuremath{^{233}\mathrm{U}}}
\newcommand{\UION}{\ensuremath{^{233}\mathrm{U}^{+}}}
\newcommand{\CHTHREEF}{\ensuremath{\mathrm{CH_3F}}}
\newcommand{\ThFDetectedRate}{500}
\newcommand{\SourceRecoilEfficiency}{10}
\newcommand{\ThFExtractedFractionOfRecoilIons}{\fpeval{round(\ThFDetectedRate/(100e3*\SourceRecoilEfficiency/100)*100)}\%}
\newcommand{\ThFRateAtMCP}{\fpeval{floor(\ThFDetectedRate/0.60,-2)}}
\newcommand{\SchiffRotationalFraction}{50}
\newcommand{\SchiffStatePreparationEfficiency}{5}
\newcommand{\SchiffReadoutEfficiency}{10}
\newcommand{\SchiffAcquisitionDays}{14}
\newcommand{\SchiffCoherenceTime}{3}
\newcommand{\SchiffWsHz}{1.7e6}
\newcommand{\SchiffMomentPerTheta}{1.0}
\newcommand{\SchiffConfidenceFactor}{1.645}
\newcommand{\ThetaExistingLimit}{1e-10}
\newcommand{\SchiffFutureSourceFactor}{10}
\newcommand{\SchiffFutureCoherenceTime}{20}
\newcommand{\SchiffDetectedIonRate}{\fpeval{\ThFDetectedRate*\SchiffRotationalFraction*\SchiffStatePreparationEfficiency*\SchiffReadoutEfficiency/1e6}}
\newcommand{\SchiffDetectedIons}{\fpeval{\SchiffDetectedIonRate*\SchiffAcquisitionDays*86400}}
\newcommand{\SchiffFrequencyResolution}{\fpeval{\SchiffConfidenceFactor*1e6/(2*pi*\SchiffCoherenceTime*sqrt(\SchiffDetectedIons))}}
\newcommand{\SchiffThetaSensitivity}{\fpeval{\SchiffFrequencyResolution*1e-6/(2*\SchiffWsHz*\SchiffMomentPerTheta)}}
\newcommand{\SchiffImprovementFactor}{\fpeval{round(\ThetaExistingLimit/\SchiffThetaSensitivity)}}
\newcommand{\SchiffFutureImprovementFactor}{\fpeval{round(sqrt(\SchiffFutureSourceFactor)*\SchiffFutureCoherenceTime/\SchiffCoherenceTime,-1)}}

\begin{document}

\title{Continuous High-Flux Offline Production of \THF{}}

\author{Huaxu Dan}
\affiliation{Department of Physics, Harvard University, Cambridge, Massachusetts 02138, USA}
\affiliation{Harvard-MIT Center for Ultracold Atoms, Cambridge, Massachusetts 02138, USA}

\author{Kenji Shu}
\affiliation{Department of Physics, Harvard University, Cambridge, Massachusetts 02138, USA}
\affiliation{Harvard-MIT Center for Ultracold Atoms, Cambridge, Massachusetts 02138, USA}
\affiliation{Fundamental Quantum Science Program (FQSP), RIKEN-TRIP, 2-1 Hirosawa, Wako, Saitama 351-0198, Japan}
\affiliation{Quantum Condensate Research Team, RIKEN Center for Emergent Matter Science (CEMS), 2-1 Hirosawa, Wako, Saitama 351-0198, Japan}

\author{Jinyue Jiang}
\affiliation{Department of Physics, Harvard University, Cambridge, Massachusetts 02138, USA}
\affiliation{Harvard-MIT Center for Ultracold Atoms, Cambridge, Massachusetts 02138, USA}

\author{Atsushi Yamaguchi}
\affiliation{Nuclear Laser Spectroscopy Research Unit, RIKEN Center for Advanced Photonics, 2-1 Hirosawa, Wako, Saitama 351-0198, Japan}
\affiliation{Graduate School of Engineering, The University of Tokyo, Bunkyo-ku, Tokyo 113-8656, Japan}

\author{Yudai Shigekawa}
\affiliation{Institute of Pure and Applied Sciences, University of Tsukuba, Tsukuba, Ibaraki 305-8577, Japan}

\author{Jonas Stricker}
\affiliation{Department of Physics, Harvard University, Cambridge, Massachusetts 02138, USA}
\affiliation{Department of Chemistry -- TRIGA Site, Johannes Gutenberg University Mainz, 55099 Mainz, Germany}
\affiliation{Helmholtz Institute Mainz, 55099 Mainz, Germany}

\author{Christoph E. D\"ullmann}
\affiliation{Department of Chemistry -- TRIGA Site, Johannes Gutenberg University Mainz, 55099 Mainz, Germany}
\affiliation{Helmholtz Institute Mainz, 55099 Mainz, Germany}
\affiliation{GSI Helmholtzzentrum f\"ur Schwerionenforschung GmbH, 64291 Darmstadt, Germany}

\author{J\"{o}rg Runke}
\affiliation{Department of Chemistry -- TRIGA Site, Johannes Gutenberg University Mainz, 55099 Mainz, Germany}
\affiliation{GSI Helmholtzzentrum f\"ur Schwerionenforschung GmbH, 64291 Darmstadt, Germany}

\author{Christoph Mokry}
\affiliation{Department of Chemistry -- TRIGA Site, Johannes Gutenberg University Mainz, 55099 Mainz, Germany}
\affiliation{Helmholtz Institute Mainz, 55099 Mainz, Germany}

\author{Lars von der Wense}
\affiliation{QUANTUM, Institut f\"ur Physik, Johannes Gutenberg-Universit\"at Mainz, 55099 Mainz, Germany}

\author{Xing Fan}
\email{xingfan@g.harvard.edu}
\affiliation{Department of Physics, Harvard University, Cambridge, Massachusetts 02138, USA}
\affiliation{Harvard-MIT Center for Ultracold Atoms, Cambridge, Massachusetts 02138, USA}
\date{\today}

\begin{abstract}
    We demonstrate a continuous offline source of \THF{}, a radioactive molecular ion with an octupole-enhanced nuclear Schiff moment, for searches for $CP$ violation beyond the standard model.
    We extract thorium recoil ions from a \qty{100}{\kilo\becquerel} \U{} source and convert them to \THF{} with fluoromethane (\CHTHREEF{}), reaching a detected rate of \qty{\ThFDetectedRate}{\per\second} at the optimal flow, about \ThFExtractedFractionOfRecoilIons{} of the recoils leaving the source.
    The molecular ion yields follow successive fluorination near the capture rate.
    The demonstrated flux would enable a nuclear Schiff moment search beyond the present limits.
\end{abstract}

\maketitle

Violation of combined charge conjugation and parity ($CP$) is a necessary condition for generating the cosmic matter--antimatter asymmetry from an initially symmetric state\,\cite{Sakharov1967}.
A permanent electric dipole moment (EDM) along a particle's spin violates parity ($P$) and time-reversal ($T$) symmetry and hence, assuming $CPT$ invariance, $CP$ symmetry\,\cite{Chupp2019,Pospelov2005,Engel2013}.
EDM searches in both the hadronic and leptonic sectors look for an energy shift that changes sign when the electric field is reversed relative to the spin.
The use of molecules has improved the limit on the electron EDM\,\cite{Roussy2023,acme2014order,acme2018improved,Loh2013,Cairncross2017,Hudson2011,Eckel2013} by more than two orders of magnitude over the best atomic experiments\,\cite{Abdullah1990,Commins1994,Regan2002}.
In the hadronic sector, the leading limits still come from neutrons and from diamagnetic atoms such as $^{199}\mathrm{Hg}$ and $^{129}\mathrm{Xe}$\,\cite{Abel2020,Graner2016,Allmendinger2019}. A major gain in sensitivity could come from molecules that contain heavy octupole-deformed nuclei, which combine the molecular enhancement with a nuclear Schiff moment enhanced by octupole correlations\,\cite{Flambaum2019,Engel2025,Butler2016,Butler1996,Parker2015,ArrowsmithKron2024,Jadbabaie2026,DeMille2024}.
Many candidate isotopes are radioactive and scarce, so producing enough molecules for measurements often requires accelerator facilities\,\cite{GarciaRuiz2020,Athanasakis2025AcF,Ballof2023,Udrescu2024RaF,Wilkins2025RaF}, while offline studies have relied on proxy isotopes\,\cite{Fan2021RaOH,Jonas2025,Conn2026Ra,Reiter2026,Claessens2026ThO}.
Producing the radioactive molecules themselves offline, at rates sufficient for precision measurements, would open such studies to many laboratories without access to accelerator facilities.

In this Letter, we demonstrate continuous offline production of \THF{}, which combines the predicted Schiff moment enhancement in \THNEU{}~(nuclear spin $I=5/2$, half-life of about 7900 years\,\cite{Kondev2026}) with a molecular electronic ground state favorable for EDM searches\,\cite{Flambaum2019,Leanhardt2011,DeMille2001,Chen2024Schiff,Ng2022,Meyer2006,Fan2025EQM,Zhou2026Schiff,Jiang2026}.
The same molecular ion with $^{232}\mathrm{Th}$ is used in a next-generation electron EDM experiment\,\cite{Ng2022,Ng2024Thesis}, whose trapping, state-preparation, and readout techniques can be adapted to \THF{}.
We obtain the thorium ions as $\alpha$-decay recoils from a \U{} source\,\cite{Eberhardt2018,Tordoff2006,VonDerWense2015,Claessens2023Th,Yamaguchi2024,Claessens2025Th,vonDerWense2016,Thielking2018,Zitzer2024,Zitzer2025,Shigekawa2026}, where the \num{1.6e5}-year half-life of \U{} ensures a continuous supply at an essentially constant rate\,\cite{Singh2020A233}.
We choose fluoromethane (\CHTHREEF{}), which contains a single fluorine atom, as the reaction gas\,\cite{Bubas2022SF6,Armentrout2026CF4,Russell2026CH3F} and add it directly to the argon~(Ar) buffer gas cell in which the \THNEU{} recoil ions are stopped.
We measure the flux of each atomic and molecular ion species with a quadrupole mass spectrometer~(QMS) and tune the \CHTHREEF{} flow to maximize the \THF{} rate.
We describe the flow-dependent yields with a model of successive fluorination and estimate the rate constants from the measured reaction time and \CHTHREEF{} density.
At the optimal \CHTHREEF{} flow, the detected \THF{} rate is \qty{\ThFDetectedRate}{\per\second}, which would statistically suffice for a nuclear Schiff moment search beyond the present limits within two weeks of data acquisition.

\begin{figure}[tb]
  \centering
  \includegraphics[width=\columnwidth]{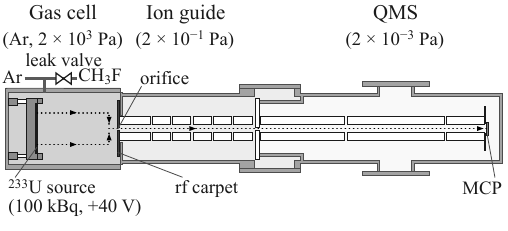}%
  \caption{Schematic of the \THF{} beamline (not to scale). \THNEU{} recoil ions from the \U{} source are stopped in the Ar buffer gas, which contains a trace amount of \CHTHREEF{}, drift to the rf carpet \qty{38}{\milli\meter} away, and are transported by a traveling wave to the exit orifice. A quadrupole ion guide carries them through the differential pumping stage to the quadrupole mass spectrometer (QMS), which selects ions by their mass-to-charge ratio and passes them to the microchannel plate (MCP) for detection.}
  \label{fig:setup}
\end{figure}

The \THF{} beamline, shown schematically in Fig.~\ref{fig:setup}, starts with a \qty{100}{\kilo\becquerel} \U{} recoil source placed in a room-temperature Ar buffer gas cell.
The \U{} source was purified from its daughter nuclides in 2015, as described in Refs.~\cite{Eberhardt2018,vonDerWense2016}.
The recoil efficiency of the source, the fraction of decays whose recoil nucleus leaves the source, is estimated to be \SourceRecoilEfficiency\%, measured by implanting the recoil daughters into a silicon detector and counting their $\alpha$ decays after the source is blocked\,\cite{VonDerWense2015}.
Before introducing any gas, we bake the gas cell under vacuum at \qty{120}{\degreeCelsius} for \qty{3}\,days and reach a base pressure below \qty{e-7}{\pascal}, with $\mathrm{H_2}$ and $\mathrm{H_2O}$ as the dominant residual gases.
We regulate the mass flow of 99.999\% pure Ar to \qty{40}\,standard cubic centimeters per minute and pass the gas through room-temperature purifiers (Entegris GPUS 70 F IX and GPUS 200 F EX).
The resulting Ar pressure in the gas cell is \qty{2e3}{\pascal}. Recoil ions from the source are thermalized and charge-reduced in the buffer gas, producing predominantly singly and doubly charged \THNEU{} ions\,\cite{Claessens2023Th}. \CHTHREEF{} (99.995\% purity) is added to the buffer gas through a precision leak valve at a partial pressure of $\sim$\qty{e-4}{\pascal}.
The recoil source is biased at \qty[retain-explicit-plus]{+40}{\volt} to push the ions toward a radio-frequency~(rf) carpet\,\cite{Wada2003Carpet,Bollen2011Carpet,Shigekawa2025}, on which a traveling wave transports them to a 0.41-mm-diameter exit orifice at its center. A segmented quadrupole ion guide collects the ions behind the orifice and transports them through a differential pumping stage at \qty{2e-1}{\pascal} to the QMS, which operates at \qty{2e-3}{\pascal}. The QMS can reach a mass resolving power of $m/\Delta m = 370(20)$, where $\Delta m$ is the full width at half maximum of the \THION{} peak.
The ions transmitted through the QMS are detected with a microchannel plate~(MCP; Hamamatsu F14844).

\begin{figure}[tb]
  \centering
  \includegraphics[width=\columnwidth]{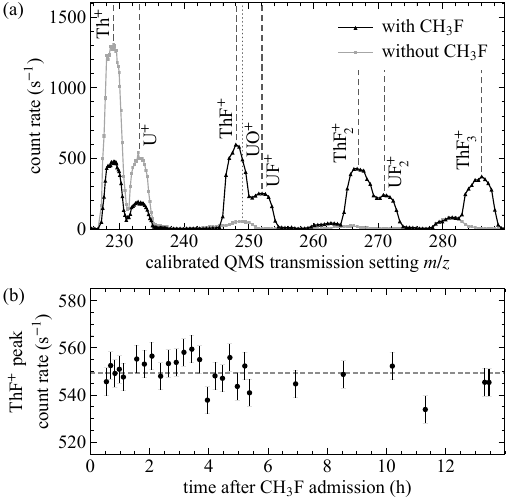}%
  \caption{(a) Mass spectra without \CHTHREEF{} (gray) and at a \CHTHREEF{} flow for which the \THF{} count rate is near its maximum (black). Dashed lines mark the $m/z$ of the assigned species; the dotted line marks $^{233}\mathrm{UO}^{+}$, which is resolved only without \CHTHREEF{}. (b) Count rate at the \THF{} peak during the first \qty{14}\,hours after \CHTHREEF{} was introduced at a constant flow, recorded in a separate run. The dashed line marks the weighted mean, \qty{549(1)}{\per\second} (statistical), and the rms scatter is \qty{1.1}{\percent}. Error bars are $1\sigma$ counting uncertainties.}
  \label{fig:spectra}
\end{figure}

We obtain stepwise fluorination of \THNEU{} ions by flowing \CHTHREEF{} into the buffer gas cell. The Schiff moment search uses the monofluoride \THF{}, so the reaction gas should add a single fluorine atom to \THION{} rather than several. At thermal energies, $\mathrm{Th}^{+}+\mathrm{CF}_4$ yielded no detectable monofluoride ions\,\cite{Armentrout2026CF4}, while $\mathrm{Th}^{+}+\mathrm{SF}_6$ favored $\mathrm{ThF}_2^{+}$ and $\mathrm{ThF}_3^{+}$\,\cite{Bubas2022SF6}, as $\mathrm{SF}_6$ can transfer several fluorine atoms in a single collision. \CHTHREEF{} has only one fluorine atom to transfer. Without \CHTHREEF{}, the two most prominent peaks in the mass spectrum of Fig.~\ref{fig:spectra}(a) are \THION{} and \UION{}, the latter sputtered from the source, and the smaller peaks are their oxides and hydroxides formed with residual oxygen and water.
With \CHTHREEF{}, the \THION{} and \UION{} peak heights decrease and new peaks appear, which we assign to \THF{}, \THF{2}, and \THF{3} ($m/z=248$, 267, and 286) and to $^{233}\mathrm{UF}^{+}$ and $^{233}\mathrm{UF}_{2}^{+}$ ($m/z=252$ and 271). The $m/z$ axis is calibrated with the \THION{2} [outside the range of Fig.~\ref{fig:spectra}(a)], \THION{}, and \UION{} peaks.
On this scale, the high-mass edges of the \THF{3} and \THION{} peaks are 56.98(8)~u apart, and those of the $^{233}\mathrm{UF}_2^{+}$ and \UION{} peaks 38.03(7)~u apart, in agreement with three and two times the fluorine mass (18.998~u). A scan with \CHTHREEF{} at a higher resolving power than in Fig.~\ref{fig:spectra}(a) shows no significant peak at $m/z=245$--247, where thorium oxides and hydroxides would appear, indicating that the $m/z=248$ peak in Fig.~\ref{fig:spectra}(a) is mainly from \THF{}, rather than from unresolved $^{229}\mathrm{ThO}^{+}$ or $^{229}\mathrm{ThOH}^{+}$.
The data of Fig.~\ref{fig:spectra} are recorded at a relaxed resolving power ($m/\Delta m \approx 80$) to increase the transmission. At this resolving power, the count rate at the \THF{} peak is \qty{549(1)}{\per\second} [Fig.~\ref{fig:spectra}(b)]. At most \qty{10}{\percent} of this is unresolved $^{233}\mathrm{UO}^{+}$ ($m/z=249$), as estimated from the spectrum without \CHTHREEF{} and consistent with the higher-resolution scan, so the detected \THF{} rate is about \qty{\ThFDetectedRate}{\per\second}. Because the detection efficiency of the MCP is at most \qty{60}{\percent}, limited by its open-area ratio, the rate arriving at the MCP exceeds \qty{\ThFRateAtMCP}{\per\second}. The rate is stable for \qty{14}\,hours after \CHTHREEF{} was introduced at a constant flow; its rms scatter of \qty{1.1}{\percent} is consistent with counting statistics [Fig.~\ref{fig:spectra}(b)].

Increasing the \CHTHREEF{} flow above the value used in Fig.~\ref{fig:spectra}(a) lowers the \THF{} count rate and shifts the population toward \THF{2} and \THF{3}.
Because a single collision with \CHTHREEF{} can add at most one fluorine atom, we attribute this to successive fluorination of \THF{} to \THF{2} and then \THF{3} by \CHTHREEF{}\,\cite{Bubas2022SF6,Zhao2006CH3F}.
We model the successive transfers as a chain of pseudo-first-order reactions to estimate their relative rate constants. Each step has the form $\mathrm{ThF}_{i-1}^{+}+\mathrm{CH_3F}\rightarrow\mathrm{ThF}_{i}^{+}+\mathrm{CH_3}$ with rate constant $k_i$ for $i=1,2,3$ ($\mathrm{ThF}_0^{+}\equiv\mathrm{Th}^{+}$). The chain ends at \THF{3}, in which thorium reaches its highest oxidation state ($+4$); we observe no \THF{4}. The ion populations evolve in the gas cell according to
\begin{subequations}\label{eq:rate_equations}
\begin{align}
\frac{dN_{\mathrm{Th}^{+}}}{dt}
&= -k_1 n\,N_{\mathrm{Th}^{+}}, \\
\frac{dN_{\mathrm{ThF}^{+}}}{dt}
&= - k_2 n\,N_{\mathrm{ThF}^{+}}+k_1 n\,N_{\mathrm{Th}^{+}}, \\
\frac{dN_{\mathrm{ThF}_2^{+}}}{dt}
&= - k_3 n\,N_{\mathrm{ThF}_2^{+}}+k_2 n\,N_{\mathrm{ThF}^{+}}, \\
\frac{dN_{\mathrm{ThF}_3^{+}}}{dt}
&= k_3 n\,N_{\mathrm{ThF}_2^{+}},
\end{align}
\end{subequations}
where $N_x$ is the number of ions of species $x$, $n$ is the \CHTHREEF{} number density, and $t$ is the reaction time. We define the fraction $f_i$ as the count rate of $\mathrm{ThF}_i^{+}$ divided by the summed count rate of the four species at the same \CHTHREEF{} flow. Before forming the fractions, we subtract the $^{233}\mathrm{UO}^{+}$ counts under the \THF{} peak (\qty{35}{\per\second} in these data) and smaller \CHTHREEF{}-independent counts under the \THF{2} and \THF{3} peaks (\num{7} and \qty{3}{\per\second}). At the flow of Fig.~\ref{fig:spectra}(a), the summed count rate is 1.3 times the \THION{} count rate without \CHTHREEF{}. We assume that the additional ions undergo the same fluorination as the others, so that they do not change the fractions.
Equation~\eqref{eq:rate_equations} gives $f_0=e^{-k_1 n t}$ for a single reaction time $t$, so the measured $f_0$ fixes $k_1 n t$ at each \CHTHREEF{} flow, and the only fit parameters are the ratios $k_2/k_1$ and $k_3/k_1$.
We fit the solution of Eq.~\eqref{eq:rate_equations} to the fractions measured at nine \CHTHREEF{} flows, as shown in Fig.~\ref{fig:kinetics}.
The fit averages the solution over the measured distribution of reaction times (see below).
This yields $k_2/k_1=1.2^{+0.4}_{-0.2}$ and $k_3/k_1=1.16^{+0.18}_{-0.30}$.
The fit reproduces the measured fractions within \qty{5}{\percent}, except for the \THF{3} fractions at the three lowest flows, which deviate by up to \qty{16}{\percent} (lower panel of Fig.~\ref{fig:kinetics}). The quoted uncertainties are dominated by two systematic effects: the relative transmission and detection efficiencies of the four species (up to $+0.23$ for $k_2/k_1$ and $+0.18$ for $k_3/k_1$) and possible differences between the rate constants on the rf carpet and in the drift region (${}^{+0.3}_{-0.2}$ for $k_2/k_1$ and $-0.3$ for $k_3/k_1$).
Because $k_2\approx k_1$, the \THF{} fraction cannot exceed about one third, close to the \qty{30}{\percent} reached in Fig.~\ref{fig:spectra}(a).

\begin{figure}[tb]
  \centering
  \includegraphics[width=\columnwidth]{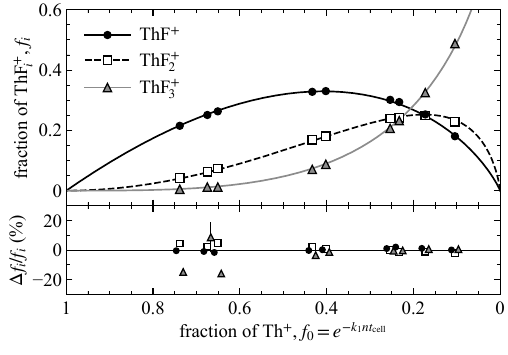}%
  \caption{Upper panel: fractions $f_i$ of \THF{}, \THF{2}, and \THF{3} among all thorium-containing ions as a function of the \THION{} fraction $f_0=e^{-k_1 n t_\text{cell}}$, measured at nine \CHTHREEF{} flows (number densities $n$) with the same distribution of reaction times in the gas cell (mean $t_\text{cell}$). The $^{233}\mathrm{UO}^{+}$ counts under the \THF{} peak and smaller backgrounds under the \THF{2} and \THF{3} peaks are subtracted. Lines show the best fit of the solution of Eq.~\eqref{eq:rate_equations}, averaged over the measured spread of reaction times. Lower panel: relative deviation of the measured fractions from the fit; the three species are offset horizontally for clarity. Error bars are $1\sigma$ statistical uncertainties, mostly smaller than the symbols.}
  \label{fig:kinetics}
\end{figure}

\begin{figure}[tb]
  \centering
  \includegraphics[width=\columnwidth]{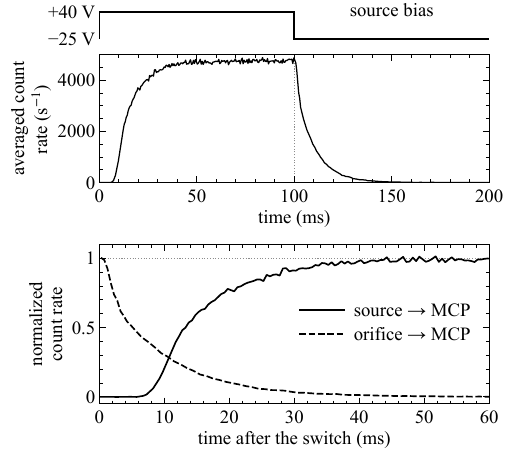}%
  \caption{Reaction time measurement. The source bias (top) alternates between \qty[retain-explicit-plus]{+40}{\volt} and \qty{-25}{\volt}; the QMS transmits all ions above $m/z\approx 200$ (rf-only mode). Upper panel: count rate at the MCP over one cycle, averaged over 2975 cycles. Lower panel: count rate normalized to the plateau after the bias is switched on (solid) and off (dashed), against the time after the switch.}
  \label{fig:time}
\end{figure}

To determine the absolute rate constants, we measure the reaction time $t_\text{cell}$ and the \CHTHREEF{} number density $n$.
We take $t_\text{cell}$ to be the mean time the ions spend in the gas cell; behind the orifice the \CHTHREEF{} density is about $10^4$ times lower (Fig.~\ref{fig:setup}), so reactions there are negligible.
We switch the recoil source bias between \qty[retain-explicit-plus]{+40}{\volt} and \qty{-25}{\volt} every \qty{100}{\milli\second}, with a transition time below \qty{5}{\micro\second}.
The positive bias allows efficient ion extraction, while the negative bias draws ions still in the cell back toward the source and stops the outgoing ion flux.
With the QMS in rf-only mode, which transmits all ions with $m/z\gtrsim 200$, we record the MCP count rate as a function of time relative to the bias switches, as shown in Fig.~\ref{fig:time}.
The mean delays of the rise and of the fall correspond to the travel times from the \U{} source to the MCP, $t_{\text{source}\rightarrow\text{MCP}}$, and from the orifice to the MCP, $t_{\text{orifice}\rightarrow\text{MCP}}$, respectively~(Fig.~\ref{fig:setup}), so that
\begin{equation}
t_{\text{source}\rightarrow\text{MCP}}=t_\text{cell}+t_{\text{orifice}\rightarrow\text{MCP}}.
\end{equation}
We measure $t_{\text{source}\rightarrow\text{MCP}}=16.8^{+0.3}_{-0.5}$~ms and $t_{\text{orifice}\rightarrow\text{MCP}}=\qty{8.57(7)}{\milli\second}$, which gives $t_\text{cell}=8.2^{+0.4}_{-0.6}$~ms. The values of $t_{\text{source}\rightarrow\text{MCP}}$ and $t_\text{cell}$ include corrections of \qty[retain-explicit-plus]{+0.11}{\milli\second} for ions that arrive more than \qty{100}{\milli\second} after the switch and \qty[retain-explicit-plus]{+0.38}{\milli\second} for ions that are not drawn back during the \qty{-25}{\volt} phase. The shapes of the rise and the fall give an rms spread of about \qty{1.4}{\milli\second} for the time in the cell.

To estimate the \CHTHREEF{} number density, we turn off the Ar flow, evacuate the gas cell with a turbomolecular pump, and measure the steady-state \CHTHREEF{} partial pressure with a residual gas analyzer.
Multiplying this pressure by the effective pumping speed of the turbomolecular pump for \CHTHREEF{} gives the \CHTHREEF{} throughput $Q$. We assume that restoring the Ar flow leaves $Q$ unchanged at the same leak valve setting.
For a well-mixed gas at steady state, the \CHTHREEF{} partial pressure in the cell during operation is $p=Q/\dot V_{\mathrm{Ar}}$, where $\dot V_{\mathrm{Ar}}$ is the volumetric Ar flow calculated from the supplied flow rate at the cell pressure and temperature.
Under the conditions of Fig.~\ref{fig:spectra}(a), where $f_0=\num{0.28(2)}$ and \THF{} makes up about \qty{30}{\percent} of the detected thorium-containing ions, we estimate $p=3^{+3}_{-1.5}\times10^{-4}$~Pa, which corresponds to a number density $n=p/(k_{\mathrm B}T)=7^{+7}_{-3.5}\times10^{10}$~\unit{\per\cubic\centi\meter} at room temperature. The uncertainty is dominated by the absolute sensitivity of the residual gas analyzer, which we assume to be accurate within a factor of two.

From the measured reaction time and number density, we obtain $k_1=-\ln f_0/(n\,t_\text{cell})=2^{+2}_{-1.0}\times10^{-9}$~\unit{\cubic\centi\meter\per\second} for $\mathrm{Th}^{+}+\mathrm{CH_3F}\rightarrow\mathrm{ThF}^{+}+\mathrm{CH_3}$. This is consistent with the capture rate constant $k_{\mathrm{cap}}=\qty{1.78e-9}{\cubic\centi\meter\per\second}$ calculated for this ion--molecule pair at $T=\qty{300}{\kelvin}$ with the Su--Chesnavich model\,\cite{Su1982Capture}. \THION{} abstracts a fluorine atom in a large fraction of its collisions with \CHTHREEF{}, as expected for the nearly barrierless insertion--elimination path found by density functional theory\,\cite{Kias2017CH3F}.
With the measured $k_2/k_1$ and $k_3/k_1$, we also obtain $k_2$ and $k_3$, as listed in Table~\ref{tab:rate_constants}. Although their central values exceed $k_{\mathrm{cap}}$, which is nearly the same for the three ions, the rate constants are consistent with it within the uncertainty of the number density.

\begin{table}[ht]
\centering
\caption{Rate constants of the reactions of the thorium-containing ions with \CHTHREEF{} in units of $\mathrm{cm^3\,s^{-1}}$. The uncertainties are dominated by that of the \CHTHREEF{} number density. The ratios $k_2/k_1$ and $k_3/k_1$ given in the text are known more precisely than the absolute values. See Eq.~\eqref{eq:rate_equations} and its description for the definitions.}
\label{tab:rate_constants}
\begin{tabular}{ccc}
\hline\hline
$k_1$ & $k_2$ & $k_3$ \\
($\mathrm{Th^+\rightarrow ThF^+}$)~~ & ~~($\mathrm{ThF^+\rightarrow ThF_2^+}$)~~ & ~~($\mathrm{ThF_2^+\rightarrow ThF_3^+}$) \\
\hline
\rule{0pt}{2.5ex}$2^{+2}_{-1.0}\times10^{-9}$ & $3^{+3}_{-1.5}\times10^{-9}$ & $3^{+3}_{-1.5}\times10^{-9}$ \\
\hline\hline
\end{tabular}
\end{table}

To assess whether the \THF{} flux is sufficient for a Schiff moment search, we estimate the statistical sensitivity of a Ramsey measurement.
With coherence time $\tau$ and $N$ detected ions, a Ramsey measurement reaches a statistical uncertainty of $\delta\nu=1.645/(2\pi\tau\sqrt{N})$ at the \qty{90}{\percent} confidence level\,\cite{Itano1993}.
With the detected \THF{} rate of \qty{\ThFDetectedRate}{\per\second}, assuming that all ions are loaded into the trap, that \SchiffRotationalFraction\% are prepared into the lowest rotational level ($J=1$) by cryogenic buffer gas cooling and optical pumping, that \SchiffStatePreparationEfficiency\% of these ions are prepared into the science states, and that \SchiffReadoutEfficiency\% of the prepared ions are detected\,\cite{Zhou2020,Caldwell2023,ng2025dissociation}, one can detect $N=\num[round-mode=figures,round-precision=2,exponent-mode=scientific]{\SchiffDetectedIons}$ ions in two weeks of data acquisition.
Assuming a coherence time limited by \qty{300}{\kelvin} blackbody radiation, $\tau=\qty{\SchiffCoherenceTime}{\second}$\,\cite{Zhou2020}, this corresponds to a frequency resolution of $\delta\nu=\qty[round-mode=places,round-precision=0]{\SchiffFrequencyResolution}{\micro\hertz}$.

The frequency resolution corresponds to a sensitivity to the nuclear Schiff moment $S$ of $\delta S=\delta\nu/(2|W_S|)$, where $W_S=\num{-\SchiffWsHz}~\text{Hz}/(e\,\text{fm}^3)$ ($-38{,}000$ atomic units) is the molecular sensitivity factor of \THF{}\,\cite{Chen2024Schiff}.
Using \THNEU{}'s conversion to the QCD vacuum angle,
$S=-5.1\,g\bar{g}_{0}~e\,\text{fm}^3$\,\cite{Flambaum2019,Zhou2026Schiff} and $g\bar{g}_{0}=0.2\,\bar{\theta}$\,\cite{Engel2025},
the estimated sensitivity for $\bar\theta$ is $\delta\bar{\theta}=\num[round-mode=figures,round-precision=2,exponent-mode=scientific]{\SchiffThetaSensitivity}$ at the \qty{90}{\percent} confidence level, a \SchiffImprovementFactor-fold improvement compared to the existing limit ($|\bar{\theta}|\lesssim\num[print-unity-mantissa=false]{\ThetaExistingLimit}$) from the $^{199}\mathrm{Hg}$ and neutron EDM experiments\,\cite{Graner2016,Abel2020}.
Another \SchiffFutureImprovementFactor-fold improvement in frequency resolution is possible by upgrading to a \SchiffFutureSourceFactor-times stronger source\,\cite{Reed2026} and using a cryogenic measurement trap ($\tau=\qty{\SchiffFutureCoherenceTime}{\second}$)\,\cite{Ng2024Thesis,Park2026Thesis}.

In summary, we have demonstrated a continuous offline source of \THF{} with a detected rate of \qty{\ThFDetectedRate}{\per\second}, approximately \ThFExtractedFractionOfRecoilIons{} of the thorium recoils that leave the \qty{100}{\kilo\becquerel} \U{} source.
A model of successive fluorination by \CHTHREEF{} describes the measured fractions of \THION{}, \THF{}, \THF{2}, and \THF{3}. At the optimal \CHTHREEF{} flow, \THF{} makes up about \qty{30}{\percent} of the detected thorium-containing ions.
The estimated rate constants of the three fluorination steps agree with the capture rate within their factor-of-two uncertainty, in line with the nearly barrierless path for the first step\,\cite{Kias2017CH3F}.
This stable, continuous \THF{} source, operated in a university laboratory, will support the development of the cooling, optical quantum control, and readout techniques needed for a nuclear Schiff moment search for $P$- and $CP$-violating physics beyond the standard model.

\begin{acknowledgments}
We thank M.~Wada, K.~Eberhardt, D.~Renisch, N.~Trautmann, R.~F.~Garcia~Ruiz, M.~P.~Reiter, K.~B.~Ng, S.~Malbrunot-Ettenauer, R.~Ferrer, A.~Claessens, D.~DeMille, J.~M.~Doyle, E.~Peik, and E.~A.~Cornell for helpful support and discussions. This work is supported by NSF Grants No.~PHY-2317134 and No.~PHY-2552714, by the RIKEN TRIP (FQSP) and CEMS initiatives, and by the Star-Friedman Challenge for Promising Scientific Research at Harvard University.
\end{acknowledgments}

\bibliography{refs}
\typeout{get arXiv to do 4 passes: Label(s) may have changed. Rerun}
\end{document}